\documentclass[journal,onecolumn]{IEEEtran}

\usepackage{amsmath,amssymb,bm}
\usepackage{cite}
\usepackage{graphicx}
\usepackage{booktabs}
\usepackage{siunitx}
\usepackage{url}
\usepackage{array}
\usepackage{multirow}
\usepackage{balance}
\usepackage{hyperref}
\hypersetup{colorlinks=true,citecolor=blue,linkcolor=blue,urlcolor=blue}
\title{Performance Analysis of Amplitude Modulation for Simultaneous Terahertz Information and Power Transfer in LEO Inter-Satellite Links}

\author{Adnan~Hanif, \textit{Member, IEEE}%
\thanks{The author is with The George Washington University, Washington, DC 20052, USA. E-mail: adnanhanif@gwu.edu.}}

\begin{document}
\maketitle

\begin{abstract}
Miniaturized satellites operating in low Earth orbit (LEO) are constrained by limited onboard energy storage and intermittent solar-energy availability. This paper investigates a Terahertz inter-satellite link in which a larger, sun-illuminated LEO platform transmits information and RF energy to a smaller satellite experiencing eclipse. An integrated receiver (IntRx) architecture is considered, wherein a GaAs Schottky-diode rectifier first converts the received amplitude-modulated waveform and the resulting low-frequency output is subsequently used for information decoding. Building on a previously developed nonlinear rectenna upper-bound formulation, we examine the harvested direct-current (DC) power associated with nonnegative amplitude distributions, including on-off keying (OOK), Gaussian, and mixture-of-Gaussian inputs. The link is modeled as a line-of-sight vacuum channel with distance-dependent free-space attenuation, directional antenna gains, and explicit transmit-power constraints. A 300-GHz carrier and the MACOM MADZ-011001 GaAs Schottky diode are adopted as the reference design. A nominal 30~W RF transmit-power ceiling and 50~dBi antenna gains are used as an optimistic link-budget study point, with distance and power sweeps included to expose the operating region. The analysis separates the analytical rectenna bound from circuit-level performance and identifies that the validation of the proposed link can be considered for a practical spacecraft charging solution.
\end{abstract}


\section{Introduction}
The growing use of miniaturized satellites and CubeSats in Earth-observation, communications, and distributed sensing missions has increased interest in spacecraft architectures that can operate with constrained onboard energy resources. Near-field WPT and 6G energy-constrained device architectures have also received attention as enabling technologies for future networks \cite{Zhang2022NearField,Nguyen2022}. Small satellites typically have limited surface area for solar arrays and restricted battery capacity. Their available solar power also varies with orbital illumination, attitude, payload duty cycle, and eclipse periods. During eclipse, the spacecraft relies on stored energy, and repeated battery cycling can constrain mission lifetime and payload operation.

Wireless power transfer between satellites has been proposed as a complementary means of redistributing energy from a larger platform with surplus generation capacity to a smaller satellite with an energy deficit. The ``power hotspot'' concept, for example, considers larger LEO satellites transferring energy to CubeSats using optical wireless power transfer \cite{Qaraqe2022}. The present work considers a radio-frequency alternative in the lower Terahertz (THz) band, where a narrow-beam inter-satellite link may support simultaneous data delivery and energy transfer. The broader THz communications context, including hardware, propagation, and system-level challenges, is discussed in \cite{Akyildiz2022THz,Sarieddeen2021,SongLee2022,Nguyen2022}. This is not intended to imply that THz RF power transfer is already a practical replacement for optical or wired power systems; rather, it provides a framework for quantifying the rate--energy tradeoff and the physical link-budget constraints.

Simultaneous wireless information and power transfer (SWIPT) exploits the fact that an electromagnetic waveform can carry both information and energy. Foundational SWIPT architectures and rate--energy tradeoffs are established in \cite{ZhangHo2013,Zhou2013,Clerckx2018,Clerckx2019}; nonlinear rectifier-aware waveform design and multi-tone excitation are studied in \cite{Collado2014,Bolos2016,ClerckxBayguzina2017}. Conventional receiver architectures often separate the information decoder and energy harvester using time switching or power splitting. An integrated receiver (IntRx) offers a lower-complexity alternative in which the incoming RF waveform is rectified and the resulting envelope or low-frequency output is used for information decoding, as investigated for pulse-position modulation and experimental SWIPT in \cite{KimClerckx2022,Pan2022}. Such an architecture is especially relevant when the receiver is severely constrained in size, mass, and power consumption.

The nonlinear behavior of the rectifying diode is central to the SWIPT rate-energy tradeoff. In earlier work, the authors developed a tractable upper bound on harvested DC power for amplitude-modulated single-carrier signals without truncating the diode exponential characteristic to a low-order Taylor polynomial \cite{HanifASK}. That analysis showed that, under suitable peak and average input-power constraints and within the convex operating region, high-peak-amplitude distributions such as OOK can maximize average harvested DC power, whereas more Gaussian-like inputs can be favorable for information transfer. A subsequent THz intensity-modulation/direct-detection study extended the analysis to a distance-dependent THz link and a MACOM GaAs Schottky-diode rectifier. The present paper applies this framework to a LEO inter-satellite scenario. The authors' subsequent work on THz pulse modulation further examined the coupled nonlinear WPT/WIT behavior of amplitude modulated waveforms using the same MADZ-011001 device family and a circuit-validated receiver model.

The main contributions of this paper are:
\begin{itemize}
  \item A system model for amplitude-modulated THz simultaneous information and power transfer between a larger sunlit LEO satellite and a smaller satellite in eclipse, using a vacuum line-of-sight channel and explicit antenna gains.
  \item An adaptation of the previously developed nonlinear GaAs Schottky rectenna upper bound to the received RF amplitude after inter-satellite propagation.
  \item A rate-energy analysis framework for OOK, Gaussian, and mixture-of-Gaussian amplitude distributions under average and peak transmit-power constraints.
  \item A reproducible link-budget study at 300~GHz, including sensitivity to transmit power and satellite separation, together with a circuit-validation plan based on the MACOM MADZ-011001 diode model.
\end{itemize}

The paper is organized as follows. Section II presents the system, channel, and nonlinear rectenna models. Section III describes the circuit-simulation framework and discusses the expected interpretation and limitations of the model, and Section IV concludes the paper.

\section{Proposed System Model}

\subsection{LEO Inter-Satellite Scenario}
We consider two satellites in LEO. Satellite~A is a larger power-rich platform with sufficient solar-array generation to support an RF power-transfer payload. Satellite~B is a smaller satellite, such as a CubeSat, temporarily in Earth's shadow. The satellites maintain line of sight and point their directional antennas toward each other. The eclipse condition is a mission-level motivation; it does not alter the vacuum propagation model itself.

The line-of-sight and eclipse conditions must be satisfied simultaneously. The optical inter-satellite power-hotspot concept in \cite{Qaraqe2022} motivates the power-rich/energy-constrained satellite pairing, but its optical link results are not transferable to the present THz channel. In particular, the geometry must place Satellite~B in eclipse while avoiding Earth occultation of the inter-satellite path. The relative orbital state, Earth occultation, antenna pointing, and contact duration are not solved by the present static link-budget model and are left as mission-geometry extensions.

\subsection{Amplitude-Modulated THz Signal}
Let the carrier frequency be \(f_c=300~\mathrm{GHz}\), with wavelength \(\lambda = {c}/{f_c}\simeq 1~\mathrm{mm}\). The real passband signal is represented as
\begin{equation}
  x(t)=\sqrt{2P_k}\,p(t-kT_s)
       \cos(2\pi f_ct+\phi), \quad kT_s\leq t<(k+1)T_s,
  \label{eq:tx}
\end{equation}
where \(P_k\) is the RF power associated with symbol \(k\), \(T_s\) is the symbol interval, \(p(t)\) is a unit-energy or explicitly power-normalized pulse, and \(\phi\) is the carrier phase. For the initial single-tone rectifier analysis, the pulse is taken to be approximately constant over the rectifier integration interval. The normalization of \(p(t)\) must be kept consistent in any numerical implementation so that \(P_k\) denotes average RF power rather than an uncalibrated amplitude parameter.

The input symbols satisfy both average and peak constraints:
\begin{equation}
  0\leq P_k\leq P_{\max}, \qquad
  \mathbb{E}[P_k]\leq P_{\mathrm{av}}.
  \label{eq:constraints}
\end{equation}
The corresponding nonnegative amplitude is \(A_k=\sqrt{P_k}\). These constraints are imposed at the transmitter. The received power is obtained after applying the inter-satellite channel gain.

\subsection{Vacuum Line-of-Sight Channel and Link Budget}
For an unobstructed far-field link, the received RF power is modeled using the Friis transmission relation:
\begin{equation}
 P_r(d)=P_tG_tG_r\eta_{\mathrm{sys}}
 \left(\frac{\lambda}{4\pi d}\right)^2,
 \label{eq:friis}
\end{equation}
where \(P_t\) is the transmitted RF power, \(G_t\) and \(G_r\) are the transmit and receive antenna power gains, \(d\) is the inter-satellite separation, and \(\eta_{\mathrm{sys}}\leq 1\) accounts for feeder, radome/window, polarization, pointing, and other implementation losses. The corresponding complex baseband channel coefficient may be written
\begin{equation}
 h(d)=\sqrt{G_tG_r\eta_{\mathrm{sys}}}
       \frac{\lambda}{4\pi d}
       e^{-j2\pi d/\lambda}.
 \label{eq:channel}
\end{equation}
The baseline model assumes vacuum propagation; atmospheric molecular absorption and atmospheric absorption noise used in terrestrial THz links are therefore not included. Pointing loss, polarization mismatch, phase noise, Doppler residuals, and hardware conversion losses are also omitted from the ideal reference link and should be introduced as sensitivity factors.

For a reference calculation, we use \(P_t=30~\mathrm{W}\), \(G_t=G_r=50~\mathrm{dBi}\), and \(\eta_{\mathrm{sys}}=1\). The 30-W value is an optimistic RF transmit-power ceiling for a 300-GHz flight transmitter. The high-gain antennas also presume accurate beam pointing. Table~\ref{tab:linkbudget} gives the corresponding free-space link budget. The received powers are optimistic upper estimates because additional losses are not yet applied.

\begin{table}[t]
\centering
\caption{Reference 300-GHz inter-satellite link budget (\(P_t=30\) W, \(G_t=G_r=50\) dBi, \(\eta_{\mathrm{sys}}=1\)).}
\label{tab:linkbudget}
\begin{tabular}{rrrr}
\toprule
\(d\) (km) & FSPL (dB) & \(P_r\) (dBm) & \(P_r\) (W)\\
\midrule
0.1 & 121.98 & 22.79 & \(1.90\times10^{-1}\)\\
0.5 & 135.96 & 8.81 & \(7.60\times10^{-3}\)\\
1 & 141.98 & 2.79 & \(1.90\times10^{-3}\)\\
5 & 155.96 & -11.19 & \(7.60\times10^{-5}\)\\
10 & 161.98 & -17.21 & \(1.90\times10^{-5}\)\\
25 & 169.94 & -25.17 & \(3.04\times10^{-6}\)\\
50 & 175.96 & -31.19 & \(7.60\times10^{-7}\)\\
\bottomrule
\end{tabular}
\end{table}

The table shows that tens of watts at the transmitter do not imply substantial RF power at the receiver over tens of kilometres. For the selected antenna gains, the received RF power falls to the microwatt range at separations of several kilometres and below. Since rectifier efficiency is strongly input-power-dependent, the DC output must be evaluated at these received levels rather than inferred from the transmitter power. This observation motivates a distance sweep that includes sub-kilometre links as well as longer inter-satellite separations.

\subsection{GaAs Schottky-Diode Rectenna}
The receiver employs an integrated rectification-and-decoding architecture. The rectenna consists of an antenna, an impedance-matching network, a single-series GaAs Schottky diode, a low-pass filter, and a load \(R_L\). The primary diode is the MACOM MADZ-011001, a GaAs flip-chip Schottky barrier diode. High-frequency Schottky detector/rectifier technology and sub-THz wireless-power demonstrations are reviewed or demonstrated in \cite{Mehdi2017,Mizojiri2018,Mizojiri2019}. The manufacturer lists a typical series resistance of approximately \(3.4~\Omega\), total capacitance of \(40~\mathrm{fF}\), and a typical cutoff-frequency specification above 1~THz \cite{MACOMMADZ}. The diode model used in the authors' earlier work adopts
\begin{equation}
 I_s=3.9667\times10^{-15}~\mathrm{A},\quad
 n=1.12,\quad R_s=3.4~\Omega,\quad V_T=25.86~\mathrm{mV}.
 \label{eq:diodeparams}
\end{equation}
The breakdown voltage and capacitance model must be taken from the exact manufacturer SPICE model used in the circuit simulator; they should not be mixed with values from a different diode revision or model card.

The ideal Shockley junction relation is
\begin{equation}
 i_d(t)=I_s\left[
 \exp\left(\frac{v_j(t)}{nV_T}\right)-1
 \right],
 \label{eq:shockley}
\end{equation}
where \(v_j(t)\) is the junction voltage. In a practical circuit, the terminal voltage also includes the series-resistance drop and junction/parasitic capacitance. Consequently, (1) is the analytical junction characteristic, whereas the circuit-level simulation must use the full nonlinear diode model.

Following the derivation in \cite{HanifASK,MezoBaricz2017}, the time-averaged diode current can be upper-bounded without truncating the exponential diode characteristic to a fourth-order polynomial. For a single-tone sinusoidal excitation and the same voltage normalization as in \cite{HanifASK}, define
\begin{equation}
 \rho=\frac{2S_r\sqrt{R_{\mathrm{ant}}}}{nV_T},
 \label{eq:rho}
\end{equation}
where \(S_r\) is the received real amplitude parameter corresponding to the available RF power at the rectifier input and \(R_{\mathrm{ant}}\) is the antenna resistance. Let \(g(\cdot)\) denote the monotonic convex function arising from the averaged diode equation and \(h(\cdot)=g^{-1}(\cdot)\) its inverse. The resulting bound is
\begin{equation}
 I_{\mathrm{dc}}\leq h\!\left\{J_0(-j\rho)\right\},
 \label{eq:idcbound}
\end{equation}
and the load DC power satisfies
\begin{equation}
 P_{\mathrm{dc}}\leq R_L
 \left[h\!\left\{J_0(-j\rho)\right\}\right]^2.
 \label{eq:pdcbound}
\end{equation}
Here \(J_0(\cdot)\) is the zeroth-order Bessel function of the first kind. The inverse function is evaluated numerically, as in the earlier work. Equation~\eqref{eq:pdcbound} is an analytical upper bound under the assumptions of the original derivation; it is not a substitute for a circuit simulation including \(R_s\), junction capacitance, matching-network loss, and the actual load.

For random amplitude-modulated symbols, the average harvested power is obtained by averaging the per-symbol rectifier output over the input distribution:
\begin{equation}
 \overline{P}_{\mathrm{dc}}(d)
 =\mathbb{E}_{P_k}\!\left[
 P_{\mathrm{dc}}\big(g(d)P_k\big)
 \right],
 \label{eq:avgdc}
\end{equation}
where \(g(d)=G_tG_r\eta_{\mathrm{sys}}(\lambda/(4\pi d))^2\) is the power gain of the inter-satellite channel. In the implementation, the mapping from available RF power at the rectifier port to the diode source amplitude is calibrated directly to avoid ambiguity in amplitude normalization.

\subsection{OOK and Amplitude Distributions}
Three representative input distributions are considered:
\begin{enumerate}
 \item \textit{OOK:} \(P_k=P_{\max}\) with probability \(p=P_{\mathrm{av}}/P_{\max}\), and \(P_k=0\) otherwise.
 \item \textit{Gaussian-derived nonnegative amplitude:} a nonnegative amplitude distribution obtained by truncating or rectifying a Gaussian random variable and then normalizing its average power to \(P_{\mathrm{av}}\).
 \item \textit{Mixture of Gaussians (MoG):} a finite mixture whose component means and variances are selected to satisfy the same average and peak constraints.
\end{enumerate}
The exact parameterization of the Gaussian and MoG distributions matches the sampling procedure in \cite{HanifASK}. A symmetric zero-mean Gaussian amplitude distribution from the earlier bipolar ASK model cannot be transferred unchanged to a nonnegative intensity-modulation model. If the harvested-power function is convex over \(0\leq P\leq P_{\max}\), the chord bound for a convex function gives
\begin{equation}
 \mathbb{E}[P_{\mathrm{dc}}(P_k)]
 \leq
 \left(1-\frac{P_{\mathrm{av}}}{P_{\max}}\right)P_{\mathrm{dc}}(0)
 +\frac{P_{\mathrm{av}}}{P_{\max}}P_{\mathrm{dc}}(P_{\max}).
 \label{eq:chord}
\end{equation}
Since \(P_{\mathrm{dc}}(0)\) is approximately zero in the idealized model, the endpoint distribution is OOK. This conclusion is conditional on convexity over the relevant received-power interval and on the stated average and peak constraints.

\subsection{Information Transfer Through the IntRx}
The information decoder observes the low-frequency output of the rectifier. Let the conditional output distribution be \(p(y|a,d)\), where \(a\) is the transmitted amplitude, \(d\) is the satellite separation, and the conditional law includes the rectifier transfer characteristic and post-detection noise. The achievable information rate is
\begin{equation}
 R(d)=\frac{1}{T_s}I(A;Y|d),
 \label{eq:rate}
\end{equation}
with
\begin{equation}
 I(A;Y|d)=
 \sum_{a\in\mathcal{A}}p_A(a)
 \int p(y|a,d)
 \log_2\frac{p(y|a,d)}{p_Y(y|d)}\,dy
 \label{eq:mi}
\end{equation}
for a discrete amplitude alphabet \(\mathcal{A}\). For continuous inputs, the sum is replaced by integration over the input distribution. The output density is
\begin{equation}
 p_Y(y|d)=\sum_{a\in\mathcal{A}}p_A(a)p(y|a,d).
\end{equation}
This formulation avoids assuming an ideal RF-domain AWGN channel when the selected receiver first rectifies and then decodes. The noise variance and conditional response must be extracted from, or calibrated against, the circuit-level receiver model. Until that calibration is completed, rate curves based on a simplified additive post-detection Gaussian-noise model should be identified as analytical estimates.

%----------------------------------------------------------------------
\section{Simulation Results and Discussion}

\subsection{System Parameters}
Table~\ref{tab:params} summarizes the baseline values. The pico-second symbol duration is retained as an initial comparison point from the earlier THz IM/DD study \cite{HanifTHzIMDD}; it is demonstrated to be compatible with the present LEO receiver's filter and noise bandwidth. A symbol-rate and receiver-time-constant consistency check is performed to interpret the corresponding rate as an achievable data rate.

\begin{table}[t]
\centering
\caption{Baseline simulation parameters.}
\label{tab:params}
\begin{tabular}{ll}
\toprule
Parameter & Baseline value / treatment\\
\midrule
Carrier frequency & \(300~\mathrm{GHz}\)\\
Wavelength & \(1~\mathrm{mm}\)\\
RF transmit-power ceiling & \(30~\mathrm{W}\) (optimistic assumption)\\
Transmit / receive antenna gain & \(50/50~\mathrm{dBi}\)\\
Additional system loss & \(0~\mathrm{dB}\) ideal reference; loss sweep required\\
Satellite separation & \(0.1\)--\(50~\mathrm{km}\)\\
Propagation & Vacuum LoS, Friis free-space attenuation\\
Diode & MACOM MADZ-011001, GaAs\\
\(I_s,n,R_s,V_T\) & \(3.9667~\mathrm{fA},1.12,3.4~\Omega,25.86~\mathrm{mV}\)\\
Symbol duration & \(158~\mathrm{ps}\), inherited starting value\\
Rectifier topology & Single-series diode, LPF, resistive load\\
Amplitude distributions & OOK, Gaussian-derived, MoG\\
\bottomrule
\end{tabular}
\end{table}

\subsection{Rectifier Circuit Validation}
\begin{figure*}[b]
\centering
\includegraphics[width=0.96\linewidth]{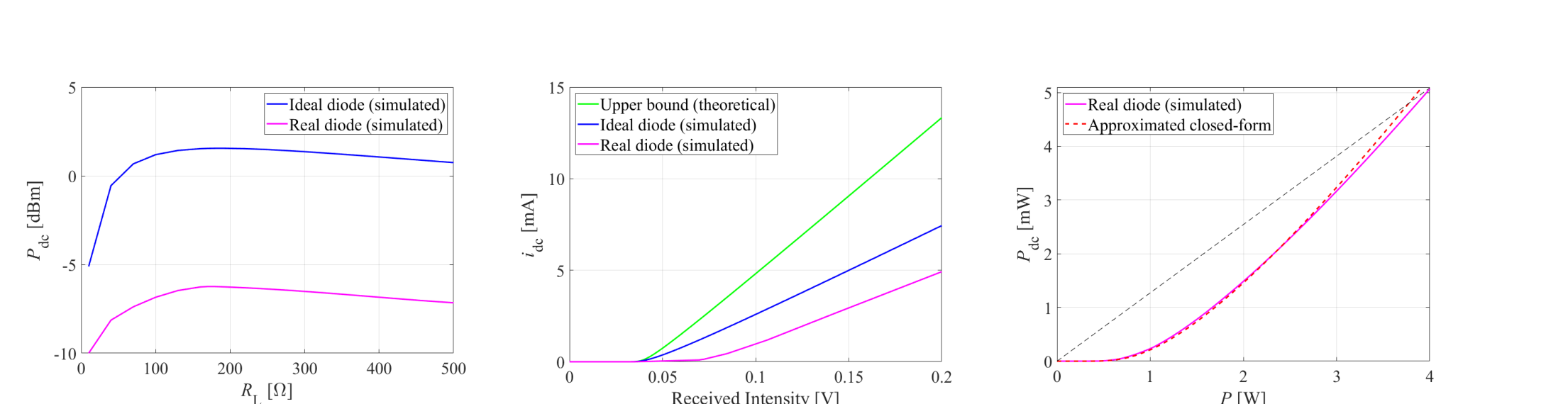}
\caption{THz IntRx rectifier characterization: load optimization, upper-bound/ideal/real-diode response, and harvested-DC convexity.}
\label{fig:imdd_rectifier}
\end{figure*}

The rectifier circuit is implemented in NI Multisim using the manufacturer MACOM MADZ-011001 SPICE model, with the single-series-diode topology. The circuit includes the antenna source impedance, input matching network, diode, low-pass filter, and load. The received RF power is swept over the range predicted by the satellite link budget. The measured quantities are the steady-state DC voltage, load current, DC output power, and RF-to-DC conversion efficiency as depicted in Fig.~\ref{fig:imdd_rectifier}. At 300~GHz, a conventional transient simulation may require a very small time step and a device model whose validity extends to the operating frequency. The MACOM product information identifies the MADZ-011001 as a high-cutoff-frequency GaAs Schottky device intended for W-band and higher-frequency use \cite{MACOMMADZ}; nevertheless, the actual rectifier layout, matching network, package parasitics, and model implementation must be validated at 300~GHz.

\subsection{Monte Carlo Simulations}
\begin{figure}[b]
\centering
\includegraphics[width=0.86\linewidth]{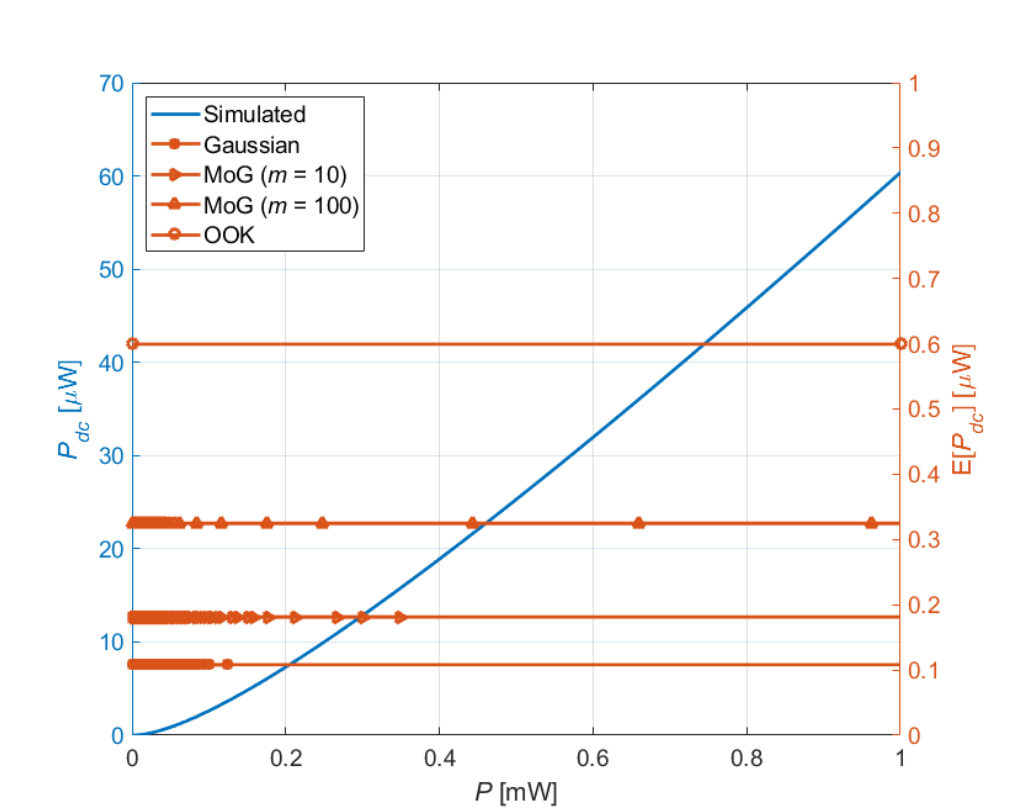}
\caption{Convexity of the harvested-DC response and comparison of Gaussian, mixture-of-Gaussian, and OOK symbol distributions.}
\label{fig:ask_distributions}
\end{figure}

For each satellite separation, the received RF power is first calculated using \eqref{eq:friis}. A large number of independent amplitude symbols are then generated for each candidate distribution including, OOK, Gaussian, and MoG. Each sample is mapped through the nonlinear rectifier response, and the resulting DC outputs are averaged to estimate \(\overline{P}_{\mathrm{dc}}\). The same average and peak transmit-power constraints are enforced for all distributions. This procedure isolates the effect of amplitude statistics from the effect of unequal average transmit power. The original Monte Carlo methodology and the analytical upper-bound solver from \cite{HanifASK} are retained wherever their assumptions remain applicable. The THz channel is changed to the inter-satellite vacuum Friis model in \eqref{eq:friis}; terrestrial molecular absorption and molecular absorption noise are not carried into the baseline satellite channel. Molecular absorption databases and channel models remain relevant to atmospheric or near-Earth links, but not to the ideal vacuum baseline \cite{JornetAkyildiz2011,Gordon2022,HanChen2018}. For calculating LEO results, this section uses the convexity of the harvested-DC response and a comparison of Gaussian, mixture-of-Gaussian, and OOK symbol distributions under fixed average-power condition as depicted in Fig.~\ref{fig:ask_distributions}. These plots retain the operating conditions and are calculated for the inter-satellite geometry accordingly. 

\begin{figure}[t]
\centering
\includegraphics[width=0.88\linewidth]{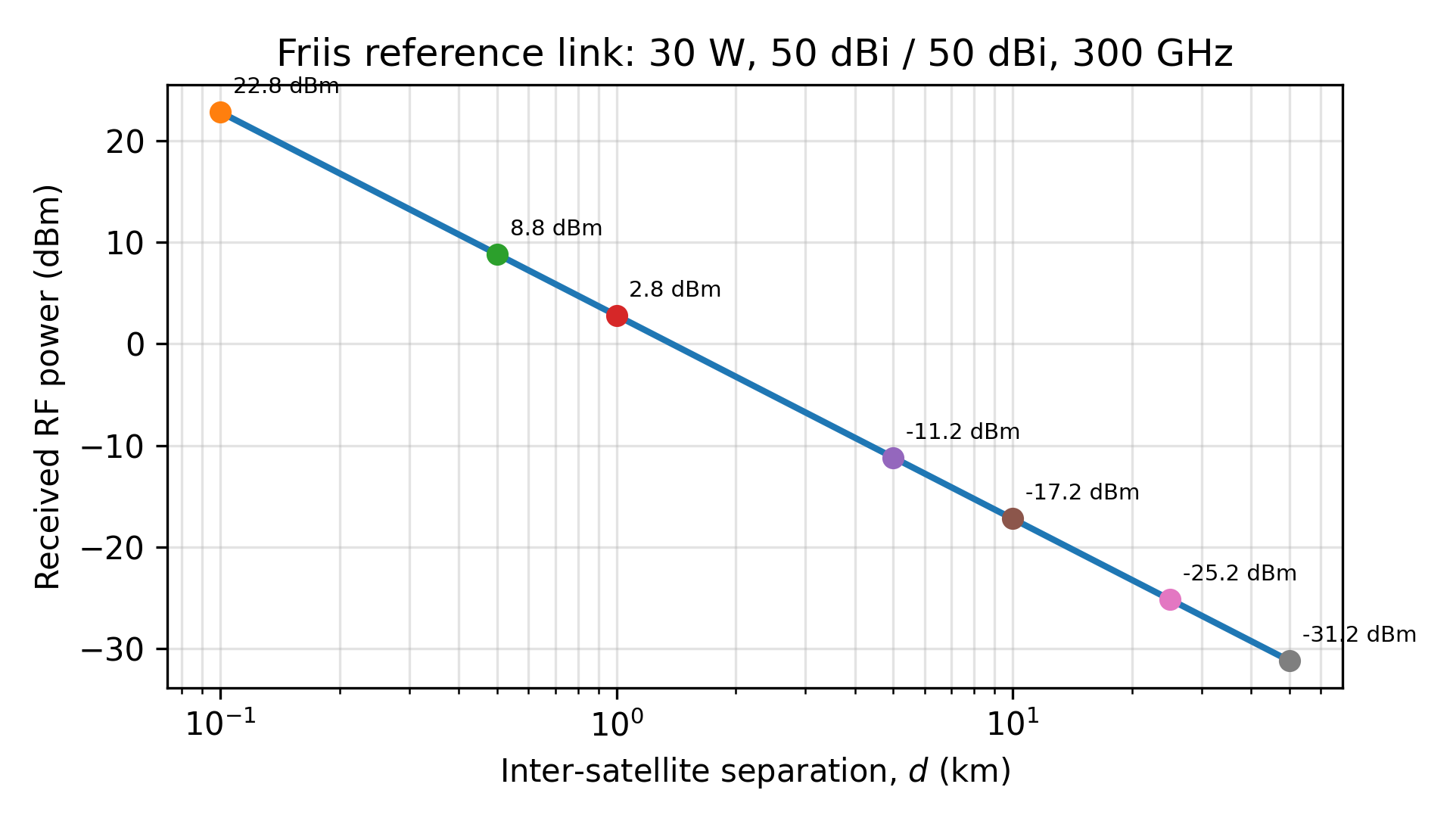}
\caption{New analytical LEO inter-satellite received-power link budget at 300~GHz using the reference assumptions of 30~W RF transmit power, 50-dBi transmit and receive antenna gains, and zero additional system loss.}
\label{fig:leo_link}
\end{figure}

\subsection{Discussion}
The new LEO-specific result is the Friis received-power link budget calculated for the assumptions in Table~\ref{tab:params}. The reference link budget in Fig.~\ref{fig:leo_link} indicates that the received RF power is highly sensitive to satellite separation, even when a 30-W transmitter and 50-dBi antennas are assumed. At separations of several kilometres, the received RF power is in the microwatt range before rectification. Since the RF-to-DC efficiency of a Schottky rectifier depends strongly on its input level and matching condition, a useful spacecraft charging rate cannot be inferred from the RF link budget alone. The circuit-level rectifier response is needed to determine whether the received power produces a measurable DC output and whether that output is meaningful relative to the receiver satellite's energy demand.

The 30-W RF transmitter assumption is deliberately optimistic for energy-constrained airborne platforms, although its platform and propagation geometry differ from the present LEO case \cite{HanifDrone2024}. At 300~GHz, generating and radiating tens of watts, maintaining high antenna efficiency, and controlling thermal dissipation are substantial hardware challenges. In addition, a 50-dBi antenna gain at both ends requires narrow beams and accurate pointing. A more realistic engineering assessment include transmitter DC-to-RF efficiency, antenna aperture and efficiency, pointing loss, polarization mismatch, feeder loss, and spacecraft power and thermal budgets. The current model is therefore a performance-analysis. The eclipse scenario also requires orbital geometry. The receiving satellite must be in Earth's shadow while the line segment joining the satellites remains unobstructed by Earth. The present analysis treats this as a feasible contact condition. A later mission-level study should use orbit propagation and Earth-occultation checks to identify valid windows and integrate the harvested energy over those windows.

Finally, the rate calculation depends on the post-rectification noise and receiver response. The rectifier is nonlinear and may compress or distort amplitude levels; the resulting symbol distinguishability depends on the low-pass filter, load, diode model, and noise. Accordingly, the final information-rate curves are to be generated using the calibrated conditional channel \(p(y|a,d)\), using a conventional RF-domain AWGN capacity expression.

\section{Conclusion}
This paper has established a nonlinear rectenna-based framework for analyzing amplitude-modulated THz simultaneous information and power transfer between LEO satellites. The model combines a vacuum free-space inter-satellite link, explicit transmit and antenna-gain constraints, a MACOM GaAs Schottky rectifier, and an integrated rectification-and-decoding receiver. The inherited analytical upper-bound method provides a tractable means of comparing amplitude distributions, while the presented circuit validation and Monte Carlo simulations quantify the gap between the bound and practical rectifier behavior. The reference link budget also highlights a central limitation: even with a tens-of-watts RF transmitter and high-gain antennas, received power declines rapidly with inter-satellite separation. The practical usefulness of the concept therefore depends on short-range geometry, high-efficiency rectification, precise pointing, and a feasible THz transmitter.

\bibliographystyle{IEEEtran}
\bibliography{references}
\end{document}